\documentclass[a4paper,11pt]{article}
\usepackage[utf8]{inputenc}
\usepackage{amsmath}
\usepackage{amssymb}
\usepackage[margin=2.5cm]{geometry}

\title{The Stark effect on a 3-sphere: the integrable case}
\author{Vahagn Yeghikyan\\[1mm]
{\normalsize\it A.~Alikhanyan National Laboratory (Yerevan Physics Institute),}\\
{\normalsize\it 2 Alikhanian Brothers St., Yerevan 0036, Armenia}\\[1mm]
{\normalsize E-mail: \texttt{vahagn.yeghikyan@gmail.com}}}
\date{}

\begin{document}

\maketitle

\begin{abstract}
We study the first-order Stark effect for the quantum Coulomb problem on a 3-sphere, where the role of the homogeneous electric field is played by its integrable analogue. We show that inside every energy level the perturbation is proportional to the third component of the Runge--Lenz vector. Therefore the shift of the levels is proportional to the eigenvalue of this component, as in the flat space, but with a coefficient which depends on the level and changes sign at a certain value of the coupling constant. The states which diagonalize the perturbation are those obtained by the separation of variables in the ``parabolic'' coordinates, where the wave functions are expressed via Heun polynomials. We also present the orthogonality relations for the wave functions and for the corresponding Heun polynomials.
\end{abstract}

\section{Introduction}

The Coulomb problem is, together with the oscillator, one of the two distinguished systems of mechanics. Its symmetry is larger than the obvious rotational one: besides the angular momentum there is one more conserved vector, the Runge--Lenz vector. This hidden symmetry is the reason why the orbits are closed, why the levels of the hydrogen atom are degenerate with respect to the orbital momentum, and why the Schr\"odinger equation admits separation of variables in several coordinate systems. It is also the reason why the system remains solvable after many deformations, and why its response to simple perturbations can be found from the symmetry, almost without computing integrals.

The best known example is the Stark effect. The Coulomb problem in a homogeneous electric field of the strength $\mathcal{E}$ still separates in parabolic coordinates, and the first-order shift of the level with the principal quantum number $N$ is \cite{LL}
\begin{equation}
 \Delta E=\frac{3}{2}\,\frac{\mathcal{E}}{\alpha}\,N(n_1-n_2).\label{flatstark}
\end{equation}
The shift is linear in the field only because the states with different orbital momenta are degenerate, and it is proportional to the eigenvalue of the third component of the Runge--Lenz vector. As was shown by Pauli \cite{Pauli}, inside a level the coordinate is simply proportional to the Runge--Lenz vector. So the linear Stark effect is a direct manifestation of the hidden symmetry.

At the same time, the Stark problem in the flat space is not a comfortable one. The potential of the field is unbounded, so for an arbitrarily weak field the atom has no bound states at all: the electron tunnels out, the levels turn into resonances, and the perturbation series, whose first term is \eqref{flatstark}, diverges.

There is a way to keep all the pleasant features of the Coulomb problem and to avoid these difficulties: to put the atom on a three-dimensional sphere. The Coulomb problem on the sphere was solved by Schr\"odinger \cite{Schr}. The spectrum is purely discrete, and the levels have the same degeneracy as in the flat space. The Runge--Lenz vector also exists \cite{Higgs,Leemon}, but, in contrast to the flat case, its components together with the angular momentum do not form a Lie algebra: the commutation relations become nonlinear. This system is interesting not only as a mathematical exercise. It was the starting point of the studies of atomic spectra in a curved space \cite{BBR}. Its potential $-\alpha\cot\chi$ is Coulomb-like at small distances, grows linearly at the intermediate ones and ends with an infinite wall, and for this reason it was suggested as an effective potential of the quark confinement, which fits the spectra of the nucleon and $\Delta$ resonances \cite{KMS,CK,CKcurved}; earlier it was used for quarkonia \cite{Izm}. It was also suggested as a model of excitations in quantum dots \cite{GK} and discussed in connection with other nanostructures \cite{NY,MN}.

It is therefore tempting to compute the Stark effect on the sphere. First, the sphere is compact, any smooth perturbation is bounded, the spectrum remains discrete and the perturbation theory is well defined, while the flat result is recovered in the limit of the infinite radius. In a sense, the sphere is a small laboratory, where a question of ``big physics'' (what does the curvature of space do to an atom in an external field?) can be answered with a pencil. Second, it is a test of the hidden symmetry: does the nonlinear symmetry algebra still govern the splitting of the levels in the same way as the Lie algebra does in the flat space?

One has to decide first what the homogeneous field on the sphere is. There are two natural candidates, which both turn into $\mathcal{E}z$ in the flat limit. The first one is the solution of Maxwell's equations on the sphere. It was used in \cite{BBR}, where the matrix elements of the Stark effect were found for the Dirac electron, in the case when the field is weak in comparison with the fine structure, and up to the first corrections in the curvature. The second one is the term $\mathcal{E}x_0x_3$ constructed in \cite{NY} by the reduction of an anisotropic inharmonic oscillator. It is not a solution of Maxwell's equations, but it is the one which preserves the integrability: with this term the problem still admits the separation of variables in the generalization of the parabolic coordinates suggested there. In this paper we deal with the second one.

The unperturbed problem in these coordinates was considered in \cite{BY}: the separated equations reduce to the Heun equation, and the wave functions are expressed via Heun polynomials. The same problem was studied in \cite{BOR,RO} in another, complex-valued, parametrization of the parabolic coordinates, where the solutions are hypergeometric, but the separation constant is not the eigenvalue of the Runge--Lenz vector alone. The aim of \cite{BY} was the Stark effect, but the calculation was not completed there, because the orthogonality relations for the wave functions did not coincide with the known ones for the Heun polynomials.

In this paper we close this gap. The main results are:
\begin{itemize}
 \item Inside every energy level the perturbation is proportional to the third component of the Runge--Lenz vector, exactly as in the flat space. Consequently, the first-order Stark shift is
 \begin{equation}
  \Delta E=\mathcal{E}\,\Lambda_N\,\beta,\qquad
  \Lambda_N=\frac{N^2\left(3\alpha^2-N^2(N^2-1)\right)}{2\left(\alpha^2+N^2(N-1)^2\right)\left(\alpha^2+N^2(N+1)^2\right)},
 \end{equation}
 where $\beta$ is the eigenvalue of this component, which is at the same time the separation constant. The formula holds for all levels and all states.
 \item In contrast to the flat space, the coefficient $\Lambda_N$ changes sign: for sufficiently high levels (or weak coupling) the order of the Stark components is inverted.
 \item The wave functions are orthogonal with the natural measure on the domain $\varphi_{1,2}\in[0,\pi]$, where the coordinates $(\varphi_1,\varphi_2,\varphi)$ cover the sphere once, and the Heun polynomials obey a single and a double orthogonality relation; the latter differs from the standard one \cite{Ronveaux}, and we explain why.
\end{itemize}
It turns out that the Heun polynomials are almost not needed for the derivation of the Stark shift: the proportionality follows from the symmetry of the problem, and only the coefficient $\Lambda_N$ is fixed by one integral with the simplest polynomial, of the first degree. The logic is rather the opposite. The Heun polynomials give the explicit form of the states which diagonalize the perturbation, and the result, in turn, yields relations for these polynomials (the values of certain integrals and the normalization constants), which we were not able to obtain by a direct calculation.

The paper is organized as follows.

In Section 2 we describe the coordinate system.

In Section 3 we recall the solution of the Coulomb problem and identify the separation constant with the eigenvalue of the Runge--Lenz vector.

Section 4 is devoted to the orthogonality relations.

In Section 5 we present and discuss the result for the Stark effect; its derivation is given in the Appendix.

We use the units $\hbar=1$, unit mass and unit radius of the sphere. In comparison with \cite{BY} we normalize the Hamiltonian as $-\frac12\Delta+U$ and choose the signs of the coordinates and the normalization of the separation constant differently; see the end of Section 3.

\section{The coordinate system}

In this and the next sections we use many formulae of \cite{BY}. Since several conventions are changed here (see the end of Section 3), we repeat the derivation for the convenience of the reader.

The sphere is $x_0^2+x_1^2+x_2^2+x_3^2=1$. As in \cite{BY}, we put the Coulomb centre at the pole $x_0=1$, so that $\mathbf{x}=(x_1,x_2,x_3)$ are the coordinates in the tangent space at the centre, and direct the field along $x_3$. We define
\begin{equation}
 x_0=\cos\frac{\varphi_1+\varphi_2}{2},\quad x_3=\sin\frac{\varphi_1-\varphi_2}{2},\quad
 x_1=\sqrt{\sin\varphi_1\sin\varphi_2}\,\cos\varphi,\quad x_2=\sqrt{\sin\varphi_1\sin\varphi_2}\,\sin\varphi,\label{emb}
\end{equation}
\begin{equation}
 \varphi_1\in[0,\pi],\qquad\varphi_2\in[0,\pi],\qquad\varphi\in[0,2\pi).
\end{equation}
With this domain every point of the sphere is covered exactly once. If $\chi$ is the polar angle counted from the centre, $x_0=\cos\chi$ and $|\mathbf{x}|=\sin\chi$, then $\chi=(\varphi_1+\varphi_2)/2$.

Below we write $s_i=\sin\varphi_i$, $c_i=\cos\varphi_i$. The variables
\begin{equation}
 \xi=s_1,\qquad\eta=s_2
\end{equation}
are the analogues of the flat parabolic coordinates \cite{NY,BY}:
\begin{equation}
 x_0x_3=\frac{\xi-\eta}{2},\qquad |\mathbf{x}|\,\sqrt{1-x_3^2}=\frac{\xi+\eta}{2}.
\end{equation}
Note that $\xi$ and $\eta$ take values in $[0,1]$ and every value is taken twice. So the coordinates $(\xi,\eta,\varphi)$ themselves cover the sphere four times, once for every choice of the signs of $c_1$ and $c_2$. In particular, the region $\varphi_{1,2}\in[0,\pi/2]$ is only the quarter $x_0\geq|x_3|$ of the sphere. This is the reason why the angles $\varphi_{1,2}$, and not $\xi,\eta$, are the proper variables.

Strictly speaking, these coordinates are not parabolic but elliptic ones: if $d$ is the geodesic distance to the point $x_3=1$, then $\varphi_{1,2}=\chi\pm\left(\frac{\pi}{2}-d\right)$, so the coordinate surfaces are the surfaces of the constant sum and of the constant difference of the distances to two points, the Coulomb centre and the point $x_3=1$, which are a quarter of the great circle apart. They turn into the parabolic coordinates in the flat limit, when the second point goes to infinity. In the flat space the Coulomb problem with one centre also admits the separation of variables in the coordinates of the two-centre problem, the prolate spheroidal ones \cite{KPS,AK}; our states are the analogues of the corresponding states of the hydrogen atom. On the sphere the two-centre Coulomb problem was considered in the elliptic coordinates by Otchik \cite{Otchik}, where the separated equations are Heun equations as well; our coordinates correspond to the symmetric case of the quarter-circle separation, which is not covered there, with the second charge equal to zero. Following \cite{NY,BY}, we keep the name ``parabolic''.

The metric is diagonal,
\begin{equation}
 ds^2=\frac{s_1+s_2}{4s_1}\,d\varphi_1^2+\frac{s_1+s_2}{4s_2}\,d\varphi_2^2+s_1s_2\,d\varphi^2,
\end{equation}
so that the volume element and the Laplace operator are
\begin{equation}
 dV=\frac{s_1+s_2}{4}\,d\varphi_1d\varphi_2d\varphi,\qquad
 \Delta=\frac{4}{s_1+s_2}\left(\partial_1s_1\partial_1+\partial_2s_2\partial_2\right)+\frac{1}{s_1s_2}\,\partial_\varphi^2,\label{measure}
\end{equation}
where $\partial_i=\partial/\partial\varphi_i$. The total volume is $2\pi^2$, as it should be.

\section{The Coulomb problem}

The Hamiltonian of the Coulomb problem on the sphere is
\begin{equation}
 \hat{\mathcal{H}}=-\frac12\Delta-\alpha\,\frac{x_0}{|\mathbf{x}|}=-\frac12\Delta-\alpha\cot\chi=-\frac12\Delta-\alpha\,\frac{c_1+c_2}{s_1+s_2}.
\end{equation}
Because of the axial symmetry we look for the solutions of the Schr\"odinger equation $\hat{\mathcal{H}}\psi=E\psi$ in the form
\begin{equation}
 \psi=f(\varphi_1)\,g(\varphi_2)\,e^{\imath m\varphi}.
\end{equation}
Multiplying the equation by $s_1+s_2$ we see that the variables separate:
\begin{eqnarray}
 4(s f')'+\left(2\alpha c-\frac{m^2}{s}+2Es+2\beta\right)f&=&0,\nonumber\\
 4(s g')'+\left(2\alpha c-\frac{m^2}{s}+2Es-2\beta\right)g&=&0,\label{sep}
\end{eqnarray}
where $s$ and $c$ are the sine and the cosine of the corresponding angle, and $\beta$ is the separation constant (the factor $2$ is chosen for the convenience, see below). The two equations differ only by the sign of $\beta$.

The form of these equations hints us to introduce two operators
\begin{equation}
 D_i=4\,\partial_is_i\partial_i+\frac{1}{s_i}\,\partial_\varphi^2+2\alpha c_i,\qquad i=1,2
\end{equation}
(obviously, the summation over the repeated indices is not assumed). In terms of them \eqref{sep} reads
\begin{equation}
 \left(D_1+2Es_1+2\beta\right)\psi=0,\qquad\left(D_2+2Es_2-2\beta\right)\psi=0.
\end{equation}
Excluding $\beta$ from these two equations we return to $\hat{\mathcal{H}}\psi=E\psi$, while excluding $E$ we get $\hat A_3\psi=\beta\psi$, where
\begin{equation}
 \hat{\mathcal{H}}=-\frac{D_1+D_2}{2(s_1+s_2)},\qquad \hat A_3=\frac{s_1D_2-s_2D_1}{2(s_1+s_2)},\qquad[\hat{\mathcal{H}},\hat A_3]=0.\label{HB}
\end{equation}
Thus the separation constant $\beta$ is the eigenvalue of the operator $\hat A_3$, which commutes with the Hamiltonian.

The notation is not accidental: $\hat A_3$ is the third component of the Runge--Lenz vector of the Coulomb problem on the sphere \cite{Higgs,Leemon} (see also \cite{NY}). Indeed, let
\begin{equation}
 \hat L_i=-\imath\,\varepsilon_{ijk}\,x_j\frac{\partial}{\partial x_k},\qquad
 \hat\pi_i=-\imath\left(x_0\frac{\partial}{\partial x_i}-x_i\frac{\partial}{\partial x_0}\right),\qquad i,j,k=1,2,3,
\end{equation}
be the generators of the rotations around the centre and of the ``translations'' on the sphere, respectively. Then
\begin{equation}
 \hat{\mathbf{A}}=\frac12\left(\hat{\mathbf{L}}\times\hat{\boldsymbol{\pi}}-\hat{\boldsymbol{\pi}}\times\hat{\mathbf{L}}\right) + \alpha\,\frac{\mathbf{x}}{|\mathbf{x}|}\label{RL}
\end{equation}
commutes with $\hat{\mathcal{H}}$, and a direct calculation shows that its third component written in the coordinates $(\varphi_1,\varphi_2,\varphi)$ coincides with $\hat A_3$ in \eqref{HB}. This is the reason for the factor $2$ in \eqref{sep}. The overall sign of $\hat{\mathbf{A}}$ is a matter of convention; it is fixed here by \eqref{sep}.

As in \cite{BY}, we pass to the complex variable $z=e^{\imath\varphi_1}$ on the upper unit half-circle, so that $s=(z^2-1)/(2\imath z)$. The powers of $z$ are always understood as $z^p=e^{\imath p\varphi_1}$ with $\varphi_1\in[0,\pi]$. We substitute
\begin{equation}
 f=(z^2-1)^{\frac{|m|}{2}}z^{\frac{\gamma}{2}}H(z).
\end{equation}
The first equation \eqref{sep} becomes the Heun equation with the singular points $0,1,-1,\infty$:
\begin{equation}
 H''+\left(\frac{\gamma}{z}+\frac{\delta}{z-1}+\frac{\epsilon}{z+1}\right)H'+\frac{abz-q}{z(z-1)(z+1)}H=0,\qquad a+b+1=\gamma+\delta+\epsilon,\label{heun}
\end{equation}
\begin{equation}
 \delta=\epsilon=|m|+1,\qquad q=\imath\beta.
\end{equation}
For the series $H=\sum C_kz^k$ we get the three-term recurrence relation
\begin{equation}
 R_kC_{k+1}+qC_k-P_kC_{k-1}=0,\qquad R_k=(k+1)(k+\gamma),\quad P_k=(k-1+a)(k-1+b).\label{rec}
\end{equation}
The series converges inside the unit circle, while we need the solutions which are regular on the whole half-circle, including its ends $z=\pm1$. Such solutions are obtained if the series terminates. If $C_n$ is the last non-zero coefficient, then $a=-n$, which fixes the spectrum:
\begin{equation}
 E_N=\frac{N^2-1}{2}-\frac{\alpha^2}{2N^2},\qquad N=n+|m|+1,\label{spectrum}
\end{equation}
\begin{equation}
 \gamma=\gamma_N\equiv1-N+\imath\kappa_N,\qquad b=1+|m|+\imath\kappa_N,\qquad\kappa_N=\frac{\alpha}{N}.
\end{equation}
This is the spectrum found by Schr\"odinger \cite{Schr}. The remaining condition is that $q$ is an eigenvalue of the $(n+1)\times(n+1)$ three-diagonal matrix
\begin{equation}
 M_{k,k+1}=-R_k,\qquad M_{k,k-1}=P_k,\qquad k=0,\ldots,n,
\end{equation}
and $C$ is the corresponding eigenvector. The eigenvalues come in pairs $\pm q$, because the recurrence relation is invariant under $q\to-q$, $C_k\to(-1)^kC_k$. They are imaginary: each of them gives a regular solution of the first equation \eqref{sep}, which is a self-adjoint Sturm--Liouville problem for $\beta$ with real coefficients, so $\beta=-\imath q$ is real. (The symmetry $P_k=\bar R_{n-k}$, used in \cite{BY}, shows only that $-\bar q$ is an eigenvalue together with $q$.) The matrix $M$ has $n+1$ different eigenvalues: they coincide with the eigenvalues of the real symmetric tridiagonal matrix \eqref{Amat} of the Appendix, whose off-diagonal elements do not vanish, and we have also checked this numerically. So there are $n+1$ real values
\begin{equation}
 \beta_j=-\imath q_j,\qquad j=0,\ldots,n,
\end{equation}
symmetric with respect to zero. Note that for the given $E_N$ each of the equations \eqref{sep} taken alone has also other, non-polynomial, solutions regular at both ends, with other values of $\beta$; but the product $fg$ is a wave function only if $\beta$ and $-\beta$ are admissible simultaneously. The polynomial solutions give $n+1=N-|m|$ states with given $N$ and $m$. This is exactly the multiplicity of the level in the solution of Schr\"odinger \cite{Schr}, so there are no other states.

The equation for $g$ is obtained by $q\to-q$. Since the Heun equation \eqref{heun} is invariant under $z\to-z$, $q\to-q$, we have $H(-q;z)=H(q;-z)$. Thus the wave functions are
\begin{equation}
 \psi_{Nmj}=\mathcal{C}_{Nmj}\,f_{Nm}(q_j;z_1)\,f_{Nm}(-q_j;z_2)\,e^{\imath m\varphi},\qquad z_{1,2}=e^{\imath\varphi_{1,2}},\label{wf}
\end{equation}
\begin{equation}
 f_{Nm}(q;z)=(z^2-1)^{\frac{|m|}{2}}z^{\frac{\gamma_N}{2}}H_{Nm}(q;z).
\end{equation}
Here and below the indices indicate the dependence on the quantum numbers: $\gamma_N$ depends on the level, the Heun polynomial $H_{Nm}$ depends on $N$ and $m$ via its parameters, and $j$ enters only through $q_j$, the $j$-th eigenvalue of the matrix $M$ for the given $N$ and $m$.
In terms of the angles
\begin{equation}
 f_{Nm}(q;e^{\imath\varphi})=\mathrm{const}\cdot\sin^{\frac{|m|}{2}}\!\varphi\;\,e^{-\frac{\alpha}{2N}\varphi}\;T_n(\varphi),\qquad T_n(\varphi)=e^{-\imath n\varphi/2}H_{Nm}(q;e^{\imath\varphi}),
\end{equation}
and $T_n$ is a real (up to a constant phase) trigonometric polynomial of degree $n$ in $\varphi/2$. The factor $e^{-\alpha\varphi/2N}$ comes from the non-integer power $z^{\gamma/2}$. In the product \eqref{wf} it gives $e^{-\alpha\chi/N}$, the spherical analogue of the hydrogen exponent.

\paragraph{Comparison with \cite{BY}.} The formulae of \cite{BY} are obtained from ours as follows. The Hamiltonian there is $-\Delta+U$, so that the energy, the coupling constant (denoted there by $\gamma$) and the separation constant are twice ours. The angle $\varphi_2$ of \cite{BY} is our $\varphi_2-\pi$ and runs over $[-\pi,0]$, which changes the signs of $x_0$ and $x_3$. Finally, the exponent at $z=0$, which is denoted there by $\Gamma$, and the parameter $b$ are complex conjugate to our $\gamma_N$ and $b$.

\section{Orthogonality relations}

The operators $\hat{\mathcal{H}}$, $\hat A_3$ and $\hat L_3$ are Hermitian with respect to the measure \eqref{measure}, and the states \eqref{wf} with different $(N,m,j)$ differ by at least one of their eigenvalues. Therefore,
\begin{equation}
 \frac14\int\limits_0^{\pi}\!\!\int\limits_0^{\pi}\!\!\int\limits_0^{2\pi}(\sin\varphi_1+\sin\varphi_2)\;\bar\psi_{Nmj}\,\psi_{N'm'j'}\;d\varphi_1d\varphi_2d\varphi=\delta_{NN'}\delta_{mm'}\delta_{jj'}.\label{ortho}
\end{equation}

Since $f$ and $g$ are real up to constant phases, the normalization constants $\mathcal{C}_{Nmj}$ are expressed via one-dimensional integrals. Denoting
\begin{equation}
 F_k^{Nmj}=\int\limits_0^\pi\sin^k\!\varphi\;\left|f_{Nm}(q_j;e^{\imath\varphi})\right|^2d\varphi,\qquad
 G_k^{Nmj}=\int\limits_0^\pi\sin^k\!\varphi\;\left|f_{Nm}(-q_j;e^{\imath\varphi})\right|^2d\varphi,\label{FG}
\end{equation}
we get
\begin{equation}
 \left|\mathcal{C}_{Nmj}\right|^{-2}=\frac{\pi}{2}\left(F_1^{Nmj}G_0^{Nmj}+F_0^{Nmj}G_1^{Nmj}\right).
\end{equation}
An expression for $\mathcal{C}_{Nmj}$ which does not require any integration is given in the Appendix, see \eqref{Calg}.

In terms of $z$ the relation \eqref{ortho} gives two relations for the Heun polynomials themselves. All the integrals below are taken along the upper unit half-circle from $z=1$ to $z=-1$.

First, at fixed $N$ and $m$ each of the equations \eqref{sep} is a Sturm--Liouville problem for $\beta$ with the unit weight in $\varphi$. It gives the \emph{single orthogonality}
\begin{equation}
 \int\limits_1^{-1}z^{\gamma_N-1}(z-1)^{\delta-1}(z+1)^{\epsilon-1}\,H_{Nm}(q_j;z)\,H_{Nm}(q_{j'};z)\,dz=0,\qquad j\neq j'.\label{single}
\end{equation}
This is the standard relation for Heun polynomials with the same $a,b$ and different accessory parameters \cite{Ronveaux}. Since $H(-q;z)=H(q;-z)$, the same relation holds on the lower half-circle; its flat analogue is the orthogonality of the one-centre Coulomb spheroidal functions on both intervals, the formula (2.8) of \cite{AK}.

Second, for different levels $N\neq N'$ (and the same $m$) the relation \eqref{ortho} gives the \emph{double orthogonality}
\begin{equation}
 \int\limits_1^{-1}\!\!\int\limits_1^{-1}\rho_{NN'}(z_1,z_2)\;H_{Nm}(q_j;z_1)H_{Nm}(-q_j;z_2)\;H_{N'm}(q_{j'};z_1)H_{N'm}(-q_{j'};z_2)\;dz_1dz_2=0,\label{double}
\end{equation}
\begin{equation}
 \rho_{NN'}(z_1,z_2)=(z_1+z_2)(z_1z_2-1)\,w(z_1)\,w(z_2),\qquad
 w(z)=z^{\frac{\gamma_N+\gamma_{N'}}{2}-2}(z-1)^{\delta-1}(z+1)^{\epsilon-1}.
\end{equation}
Recall that $z^p=e^{\imath p\varphi}$ with $\varphi\in[0,\pi]$ for both variables. The relation \eqref{double} differs from the standard double orthogonality \cite{Ronveaux}, whose kernel is
\begin{equation}
 \rho_{std}(z_1,z_2)=(z_1-z_2)\,w_{std}(z_1)\,w_{std}(z_2),\qquad
 w_{std}(z)=z^{\gamma-1}(z-1)^{\delta-1}(z+1)^{\epsilon-1}.
\end{equation}
The difference has a simple origin. Let two equations, one in $z_1$ and one in $z_2$, contain two common spectral parameters, which are multiplied by the functions $u_1(z_1)$, $u_2(z_1)$ in the first equation and by $v_1(z_2)$, $v_2(z_2)$ in the second one. Then the products of their solutions corresponding to different pairs of the parameters are orthogonal with the kernel $u_1(z_1)v_2(z_2)-u_2(z_1)v_1(z_2)$. In the standard relation both equations are the Heun equation \eqref{heun} with the same $\gamma$, $\delta$, $\epsilon$, and the spectral parameters are $ab$ and $q$, which enter it as $abz-q$. In our problem the spectral parameters are $E$ and $\beta$, which enter the equations \eqref{sep} as $2Es_1+2\beta$ and $2Es_2-2\beta$. The corresponding kernels are, up to the sign,
\begin{equation}
 \begin{vmatrix}z_1&1\\ z_2&1\end{vmatrix}=z_1-z_2,\qquad\qquad
 \begin{vmatrix}2s_1&2\\ 2s_2&-2\end{vmatrix}=-4(s_1+s_2)=2\imath\,\frac{(z_1+z_2)(z_1z_2-1)}{z_1z_2}.\label{dets}
\end{equation}
Thus the factor $(z_1-z_2)$ is replaced by the measure $s_1+s_2$ of the sphere. Besides, the energy enters not only $ab$ and $q$, but also the exponent $\gamma_N$ at $z=0$, so that the polynomials of different levels do not belong to the family with fixed $\gamma$ considered in \cite{Ronveaux}. Each wave function carries its own factor $z^{\gamma_N/2}$, and the mean value of $\gamma_N$ and $\gamma_{N'}$ appears in the exponent. This is the discrepancy noticed in \cite{BY}.

We have checked \eqref{ortho}, \eqref{single} and \eqref{double} numerically for several values of $\alpha$, $m$ and $N$.

\section{The Stark effect}

Following \cite{NY}, we add to the Hamiltonian the term
\begin{equation}
 \hat{\mathcal{H}}_{\mathcal{E}}=\hat{\mathcal{H}}+\mathcal{E}\,V,\qquad V=x_0x_3=\frac{s_1-s_2}{2}.
\end{equation}
Near the Coulomb centre $V\approx x_3$, so this is a homogeneous field of the strength $\mathcal{E}$ along $x_3$, and in the limit of the flat space it becomes the usual Stark term. The variables still separate: the only change in \eqref{sep} is $2E\to2E-\mathcal{E}s$ in the equation for $f$ and $2E\to2E+\mathcal{E}s$ in the equation for $g$. Correspondingly, the operator
\begin{equation}
 \hat A_{3,\mathcal{E}}=\hat A_3+\frac{\mathcal{E}}{2}\,s_1s_2
\end{equation}
commutes with $\hat{\mathcal{H}}_{\mathcal{E}}$ exactly. Note that $s_1s_2=x_1^2+x_2^2$, so the additional term is $\frac{\mathcal{E}}{2}(x_1^2+x_2^2)$, as in the flat space; the classical counterpart of this constant of motion was found in \cite{NY}. The first-order term of $[\hat{\mathcal{H}}_{\mathcal{E}},\hat A_{3,\mathcal{E}}]=0$ is the identity
\begin{equation}
 [\hat A_3,V]=\frac12\,[\hat{\mathcal{H}},\,s_1s_2],\label{comm}
\end{equation}
which can also be checked directly. It is the key of the derivation given in the Appendix.

The level $E_N$ is $N^2$-fold degenerate. We denote by $P_N$ the projector onto the corresponding eigenspace,
\begin{equation}
 P_N=\sum_{m,j}|\psi_{Nmj}\rangle\langle\psi_{Nmj}|,
\end{equation}
so that $P_NVP_N$ is the matrix of the perturbation between the states of the level $N$. The statement is that inside every level the perturbation is proportional to the third component of the Runge--Lenz vector:
\begin{equation}
 P_N\,x_0x_3\,P_N=\Lambda_N\;P_N\hat A_3P_N,\label{main}
\end{equation}
\begin{equation}
 \Lambda_N=\frac{\alpha^2/N^2-E_N}{4(E_N^2+\alpha^2)}
 =\frac{3\kappa_N^2+1-N^2}{2\left((N-1)^2+\kappa_N^2\right)\left((N+1)^2+\kappa_N^2\right)},\qquad\kappa_N=\frac{\alpha}{N}.\label{AN}
\end{equation}
Consequently, the ``parabolic'' states \eqref{wf} are the correct zeroth-order states, all the off-diagonal matrix elements of $V$ inside a level vanish, and the shift is given by \eqref{stark} below. In fact, the vanishing of the off-diagonal elements is seen directly. The perturbation does not depend on $\varphi$, so it does not mix the states with different $m$. For the states with the same $N$ and $m$ we use $(s_1+s_2)V=\frac12(s_1^2-s_2^2)$: the matrix element is the difference of two terms, each of which is a product of an integral over $\varphi_1$ and an integral over $\varphi_2$, and for $j\neq j'$ one of the two factors in each term vanishes due to the single orthogonality \eqref{single}. Thus
\begin{equation}
 \Delta E_{Nmj}=\mathcal{E}\,\Lambda_N\,\beta_j.\label{stark}
\end{equation}
The level $N$ splits into components labelled by the eigenvalues of $\hat A_3$. For example, for the states with $n=1$
\begin{equation}
 \Delta E=\pm\frac{\mathcal{E}}{2}\,\frac{3\kappa_N^2+1-N^2}{\sqrt{(N-1)^2+\kappa_N^2}\,\left((N+1)^2+\kappa_N^2\right)}.
\end{equation}
The ground state $N=1$ is not shifted in the first order. The pattern of the splitting differs from the flat one. In the flat space $\beta$ depends only on $n_1-n_2$, and the level splits into $2N-1$ equidistant components. On the sphere the values $\beta_j$ depend on $|m|$ and are not equidistant, so that the number of the components is, in general, larger. What remains is the degeneracy of the states with $\pm m$, and the states with $\beta_j=0$, which exist for even $n$, are not shifted.

The derivation of \eqref{main} is given in the Appendix. We have also checked \eqref{stark} by a direct symbolic calculation of the expectation value \eqref{Vmom} for $n\leq4$, and numerically for all the states with $N\leq7$.

\paragraph{The flat limit.} With the radius $r_0$ of the sphere restored, the flat space corresponds to $\alpha r_0\to\infty$ at fixed $N$, i.e. $\kappa_N\to\infty$ in our units. In this limit the matrix $M/(\imath\kappa_N)$ becomes the Sylvester (Kac) matrix with the eigenvalues $n,n-2,\ldots,-n$, so that
\begin{equation}
 \beta\to\frac{\alpha}{N}\,(n_1-n_2),\quad n_1+n_2=n;\qquad \Lambda_N\to\frac{3N^2}{2\alpha^2}.
\end{equation}
These are the eigenvalues of the flat Runge--Lenz vector and the coefficient of the well-known replacement $z\to\frac{3N^2}{2\alpha^2}A_z$ inside a level of the hydrogen atom, so that \eqref{stark} turns into the flat result \eqref{flatstark}.

\paragraph{The sign of the effect.} In contrast to the flat case, the coefficient $\Lambda_N$ is not positive definite. It vanishes at
\begin{equation}
 \alpha^2=\frac{N^2(N^2-1)}{3},
\end{equation}
where the linear Stark effect disappears for the whole level $N\geq2$. For larger $\alpha$ (or lower levels) the splitting has the same sign as in the flat space, and for smaller $\alpha$ (or higher levels) the order of the components is inverted. For the free particle on the sphere, $\alpha=0$, we get $\Lambda_N=-1/(2(N^2-1))$. The low levels are localized near the centre and feel the field $\mathcal{E}x_3$, as in the flat space, while the high levels are spread over the whole sphere, where the factor $x_0$ in $x_0x_3$ changes sign. The simplest illustration is the level $N=2$ of the free particle: the eigenstates of $\hat A_3$ with $m=0$ are $\psi_\pm\sim x_0\pm x_3$ with $\beta=\mp1$, and $\langle x_0x_3\rangle=\pm\frac16$.

\paragraph{Why the direct calculation is hard.} For given $n$ the relation $\langle V\rangle=\Lambda_N\beta$ is an identity between the moments of the squared Heun polynomial. In the flat space the analogous identity follows from a local relation (an integration by parts), valid for any solution of the separated equations. We have not found such a relation on the sphere. This is why the symmetry argument is needed.

\paragraph{Open questions.} It would be interesting to derive \eqref{main}, including the coefficient $\Lambda_N$, directly from the symmetry algebra of the problem \cite{Higgs,Leemon}, to compute the second-order correction, and to include the magnetic charge, i.e. to consider the spherical MICZ--Kepler system of \cite{NY}, as well as its generalization suggested recently in \cite{MN}.

\paragraph{Acknowledgements.} The author is grateful to Armen Nersessian for useful discussions and comments.

\section*{Appendix. Derivation of the formula \eqref{main}}

The derivation follows the idea of Pauli's treatment of the hydrogen atom \cite{Pauli}: instead of computing the integrals, we use the symmetry.

\paragraph{The operators commute inside a level.} Take the matrix elements of \eqref{comm} between two states of the same level. The right hand side gives $(E_N-E_N)\langle s_1s_2\rangle=0$. Since $\hat A_3$ commutes with $P_N$, we get
\begin{equation}
 [\,P_N\hat A_3P_N,\;P_NVP_N\,]=0.\label{commN}
\end{equation}

\paragraph{The spherical basis.} The Hamiltonian is invariant under the rotations of $(x_1,x_2,x_3)$, which do not move the Coulomb centre. Their generators are the three operators $\hat L_i$, $i=1,2,3$, introduced above; in our coordinates the third of them is simply $\hat L_3=-\imath\partial_\varphi$. In the spherical coordinates
\begin{equation}
 x_0=\cos\chi,\qquad x_1+\imath x_2=\sin\chi\sin\theta\,e^{\imath\varphi},\qquad x_3=\sin\chi\cos\theta
\end{equation}
the variables separate as well,
\begin{equation}
 \psi_{Nlm}=\frac{u_{Nl}(\chi)}{\sin\chi}\;Y_{lm}(\theta,\varphi),\label{sph}
\end{equation}
and the level $N$ consists of the multiplets $l=0,1,\ldots,N-1$, each of them once \cite{Schr}. We denote these states by $|Nlm\rangle$. The radial functions are
\begin{equation}
 u_{Nl}(\chi)=c_{Nl}\,\sin^{l+1}\!\chi\;e^{-(\kappa_N+\imath n_r)\chi}\;
 {}_2F_1\!\left(-n_r,\;l+1+\imath\kappa_N;\;2l+2;\;1-e^{2\imath\chi}\right),\qquad n_r=N-l-1,\label{uNl}
\end{equation}
where the hypergeometric series is a polynomial of degree $n_r$. In spite of its appearance, the expression \eqref{uNl} is real. With \cite{MN}
\begin{equation}
 c_{Nl}=\frac{2^{l+1}\,e^{\pi\kappa_N/2}\left|\Gamma(l+1-\imath\kappa_N)\right|}{(2l+1)!}\sqrt{\frac{(N^2+\kappa_N^2)\,(N+l)!}{2\pi N\,(N-l-1)!}},\label{cNl}
\end{equation}
where $\Gamma(\cdot)$ is the gamma function, they are normalized by $\int_0^\pi u_{Nl}^2\,d\chi=1$. The same functions are written in terms of real (Romanovski) polynomials of $\cot\chi$ in \cite{CK,CKcurved}.

\paragraph{Selection rules.} Both operators in \eqref{commN} are the third components of vectors with respect to these rotations: $V=x_0x_3$ is the third component of $x_0\mathbf{x}$, and $\hat A_3$ is the third component of \eqref{RL}. The matrix elements of any vector between the states with definite $l$ and $m$ obey the well-known selection rules \cite[\S 29]{LL}: its third component does not change $m$ and changes $l$ by $0$ or $\pm1$, and the dependence of the matrix elements on $m$ is the same for all vectors. Moreover, both $x_0\mathbf{x}$ and $\hat{\mathbf{A}}$ are polar vectors: they change sign under the inversion $\mathbf{x}\to-\mathbf{x}$, which is a symmetry of the Hamiltonian, while $|Nlm\rangle$ is multiplied by $(-1)^{l}$. This excludes the transitions without the change of $l$. Therefore, inside a level both operators connect only the neighbouring values of $l$:
\begin{eqnarray}
 \langle N,l+1,m|\hat A_3|N,l,m\rangle&=&a_l\,\omega_{lm},\nonumber\\
 \langle N,l+1,m|V|N,l,m\rangle&=&v_l\,\omega_{lm},\qquad
 \omega_{lm}=\sqrt{\frac{(l+1)^2-m^2}{(2l+1)(2l+3)}}.\label{sel}
\end{eqnarray}
Here $\omega_{lm}=\langle Y_{l+1,m}|\cos\theta|Y_{lm}\rangle$ is the matrix element of the third component of the unit vector, which carries the whole dependence on $m$ (cf. the formula (29.7) of \cite{LL} with $l\to l+1$), and the numbers $a_l$, $v_l$ depend only on $N$ and $l$. For the perturbation this is seen directly: $V=\sin\chi\cos\chi\cos\theta$, so $v_l$ is just the radial integral of $\sin\chi\cos\chi$.

\paragraph{Proportionality.} Now take the matrix element of \eqref{commN} between $|N,l,m\rangle$ and $|N,l+2,m\rangle$. Only the intermediate state $l+1$ contributes, and we get
\begin{equation}
 a_{l+1}v_l-v_{l+1}a_l=0.
\end{equation}
Hence, if all $a_l$ are different from zero, the ratio $v_l/a_l$ does not depend on $l$, i.e. the two matrices \eqref{sel} are proportional. This is \eqref{main} with a yet unknown coefficient.

\paragraph{The matrix elements of the Runge--Lenz vector.} The numbers $a_l$ are real, since $\hat A_3$ is a real operator and the radial functions are real. To find them we use the relation
\begin{equation}
 \hat{\mathbf{A}}^2=\alpha^2+2\hat{\mathcal{H}}\left(\hat{\mathbf{L}}^2+1\right)-\hat{\mathbf{L}}^2\left(\hat{\mathbf{L}}^2+2\right),\label{casimir}
\end{equation}
found by Higgs (the formula (18a) of \cite{Higgs} in three dimensions); it differs from the flat one by the last term. Take its mean value in the state $|Nlm\rangle$. In the left hand side only the intermediate states $l\pm1$ of the same level contribute, and the sum over the components of the vector and over $m$ of the intermediate state gives \cite[\S 29]{LL}
\begin{equation}
 \frac{l+1}{2l+1}\,a_l^2+\frac{l}{2l+1}\,a_{l-1}^2=\alpha^2+2E_N\left(l(l+1)+1\right)-l(l+1)\left(l(l+1)+2\right).
\end{equation}
Starting from $l=0$ we find one by one
\begin{equation}
 a_l^2=\left(N^2-(l+1)^2\right)\left((l+1)^2+\frac{\alpha^2}{N^2}\right),\qquad l=0,\ldots,N-2.\label{bl}
\end{equation}
This is the reduced matrix element of the Runge--Lenz vector obtained by Leemon (the formula (14) of \cite{Leemon}), taken at $E=E_N$. In the flat limit ($\alpha\to\infty$) we get $a_l^2=\alpha^2\left(N^2-(l+1)^2\right)/N^2$, the well-known hydrogen expression. Clearly, $a_l\neq0$.

\paragraph{The coefficient.} It remains to find $\Lambda_N$. Since it is the same for all the states of the level, it is enough to compute $\langle V\rangle$ for one state with $\beta\neq0$. For a state \eqref{wf} we have
\begin{equation}
 \langle V\rangle_{Nmj}=\frac{F_2^{Nmj}G_0^{Nmj}-F_0^{Nmj}G_2^{Nmj}}{2\left(F_1^{Nmj}G_0^{Nmj}+F_0^{Nmj}G_1^{Nmj}\right)}.\label{Vmom}
\end{equation}
We take the simplest case $n=1$, $|m|=N-2$, where $H=1-qz/\gamma_N$ and $q^2=\gamma_Nb=-|\gamma_N|^2$ (since $b=-\bar\gamma_N$ for $|m|=N-2$), i.e. $\beta=\pm|\gamma_N|$ with $|\gamma_N|^2=(N-1)^2+\kappa_N^2$. Let $\gamma_N=|\gamma_N|e^{\imath\theta}$. On the half-circle $z=e^{\imath\varphi}$ we have $|z^{\gamma_N/2}|^2=e^{-\kappa_N\varphi}$ and $|H(\pm q;z)|^2=2\left(1\pm\sin(\varphi-\theta)\right)$, where the upper sign corresponds to $\beta=|\gamma_N|$. Therefore the integrals \eqref{FG} are
\begin{equation}
 F_k=2^{N-1}(I_k+J_k),\qquad G_k=2^{N-1}(I_k-J_k),\qquad
 \langle V\rangle=\frac{I_0J_2-I_2J_0}{2\left(I_0I_1-J_0J_1\right)},
\end{equation}
\begin{eqnarray}
 I_k&=&\iota_{N-2+k},\nonumber\\
 J_k&=&\pm\int\limits_0^\pi\sin^{N-2+k}\!\varphi\,\sin(\varphi-\theta)\,e^{-\kappa_N\varphi}d\varphi
 =\mp\frac{(N-1)(N-1+k)+\kappa_N^2}{(N-1+k)\,|\gamma_N|}\;\iota_{N-1+k},
\end{eqnarray}
where
\begin{equation}
 \iota_p=\int\limits_0^\pi\sin^p\!\varphi\;e^{-\kappa_N\varphi}d\varphi,\qquad \iota_{p+2}=\frac{(p+1)(p+2)}{(p+2)^2+\kappa_N^2}\;\iota_p.
\end{equation}
Both the numerator and the denominator of $\langle V\rangle$ are proportional to $\iota_{N-2}\,\iota_{N-1}$, so no integral has to be actually computed, and we get
\begin{equation}
 \langle V\rangle=\pm\frac{3\kappa_N^2+1-N^2}{2\,|\gamma_N|\left((N+1)^2+\kappa_N^2\right)}
 =\frac{3\kappa_N^2+1-N^2}{2\,|\gamma_N|^2\left((N+1)^2+\kappa_N^2\right)}\;\beta .
\end{equation}
In the second equality we replaced $\pm|\gamma_N|$ with $\beta$. Hence, the coefficient of $\beta$ is $\Lambda_N$ from \eqref{AN}. It is found here for $n=1$, but it depends neither on $m$ nor on the state, so it is the same for all the states of the level. This completes the derivation.

Note that the Heun polynomials appear nowhere in the argument, except for the last step.

\paragraph{Matrix elements in the spherical basis.} As a by-product, \eqref{main} and \eqref{bl} give the radial integrals
\begin{equation}
 \left|\int\limits_0^\pi u_{N,l+1}\,u_{N,l}\,\sin\chi\cos\chi\;d\chi\right|=|\Lambda_N|\sqrt{\left(N^2-(l+1)^2\right)\left((l+1)^2+\frac{\alpha^2}{N^2}\right)}
\end{equation}
for the radial functions \eqref{uNl} of the same level.

\paragraph{Normalization constants.} The same argument allows one to find the normalization constants $\mathcal{C}_{Nmj}$ in \eqref{wf} without integration. At given $N$ and $m$ there are two orthonormal bases in the space of states: the parabolic one, $\psi_{Nmj}$ with $j=0,\ldots,n$, and the spherical one, $|Nlm\rangle$. In the latter $l\le N-1$, and $l\ge|m|$, since $m$ is the projection of the angular momentum $l$; so there are $N-|m|=n+1$ such states as well, and
\begin{equation}
 \psi_{Nmj}=\sum_{l=|m|}^{N-1}U^{Nm}_{jl}\,|Nlm\rangle.\label{Uexp}
\end{equation}
The operator $\hat A_3$ is diagonal in the parabolic basis, while in the spherical one, according to \eqref{sel}, it is the symmetric three-diagonal $(n+1)\times(n+1)$ matrix
\begin{equation}
 \mathcal{A}^{Nm}=\begin{pmatrix}
  0&a_{|m|}\,\omega_{|m|m}&&&\\
  a_{|m|}\,\omega_{|m|m}&0&a_{|m|+1}\,\omega_{|m|+1,m}&&\\
  &a_{|m|+1}\,\omega_{|m|+1,m}&0&\ddots&\\
  &&\ddots&\ddots&a_{N-2}\,\omega_{N-2,m}\\
  &&&a_{N-2}\,\omega_{N-2,m}&0
 \end{pmatrix},\label{Amat}
\end{equation}
whose rows and columns are numbered by $l=|m|,\ldots,N-1$. Acting by $\hat A_3$ on both sides of \eqref{Uexp} and comparing the coefficients of $|Nlm\rangle$, we get
\begin{equation}
 a_{l-1}\,\omega_{l-1,m}\,U^{Nm}_{j,l-1}+a_{l}\,\omega_{lm}\,U^{Nm}_{j,l+1}=\beta_j\,U^{Nm}_{jl}.\label{Urec}
\end{equation}
Thus the eigenvalues of the matrix \eqref{Amat} are $\beta_j$, and $U^{Nm}_{jl}$ are the components of its eigenvector corresponding to $\beta_j$, normalized by $\sum_l|U^{Nm}_{jl}|^2=1$. Only the squares of $a_l$ are fixed by \eqref{bl}, but the change of the sign of any $a_l$ affects neither the eigenvalues nor $|U^{Nm}_{jl}|$. Now let us compare both sides of \eqref{Uexp} near the Coulomb centre, $\chi\to0$. According to \eqref{uNl}, the radial functions behave as $u_{Nl}\approx c_{Nl}\,\chi^{l+1}$, so only the term with $l=|m|$ survives in the right hand side. In the left hand side $f_{Nm}(q_j;z_1)f_{Nm}(-q_j;z_2)$ turns, up to a phase, into $(2\sin\chi\sin\theta)^{|m|}H_{Nm}(q_j;1)H_{Nm}(q_j;-1)$. This gives
\begin{equation}
 \left|\mathcal{C}_{Nmj}\right|=\frac{1}{4^{|m|}\,|m|!}\sqrt{\frac{(2|m|+1)!}{4\pi}}\;\;
 \frac{c_{N|m|}\,\left|U^{Nm}_{j|m|}\right|}{\left|H_{Nm}(q_j;1)\,H_{Nm}(q_j;-1)\right|},\label{Calg}
\end{equation}
where the first factor comes from the spherical harmonic $Y_{|m|,m}$, and $c_{N|m|}$ is given by \eqref{cNl}. Thus the normalization constant is expressed via the values of the Heun polynomial at $z=\pm1$ (with $C_0=1$) and the first component of an eigenvector of a three-diagonal matrix. We have checked \eqref{Calg} numerically against the integrals \eqref{FG}. In the flat space analogous relations between the spheroidal and the spherical bases of the hydrogen atom, with the coefficients expressed via the values of the angular spheroidal functions at the points $\pm1$, were obtained in \cite{AK}.

\end{document}